\documentclass[
]{ceurart}

\usepackage{listings}
\usepackage{float}
\usepackage{subcaption}
\usepackage{graphicx} % Usually already included

\newcommand{\PMT}{\texttt{PMT}}
\newcommand{\PPMT}{\texttt{PPMT}}
\newcommand{\RICK}{\texttt{RICK}}
\newcommand{\HEFFTE}{\texttt{HeFFTe}}

\begin{document}

\copyrightyear{2026}
\copyrightclause{Copyright for this paper by its authors.
  Use permitted under Creative Commons License Attribution 4.0
  International (CC BY 4.0).}

\conference{ITADATA-WS 2026: The 5$^{th}$ Italian Conference on Big Data and Data Science – Workshops, November 10–12, 2026, Bari, Italy}

\title{PPMT: A Scalable and Hardware-Aware Power Measurement Toolkit for Distributed HPC Applications}
\subtitle{First release and application to a radio-interferometric imaging code on CPU and GPU nodes}

\author[1,2]{David Goz}[%
orcid=0000-0001-9808-2283,
email=david.goz@inaf.it
]
\cormark[1]
\address[1]{INAF - Osservatorio Astronomico di Trieste, via Tiepolo 11, Trieste, 34143, TS, Italy}
\address[2]{ICSC – Centro Nazionale di Ricerca in High Performance Computing, Big Data e
Quantum Computing, via Magnanelli 2, Bologna, 40033, BO, Italy}

\author[1,2]{Giovanni Lacopo}[%
orcid=0009-0008-0788-2516,
email=giovanni.lacopo@inaf.it
]

\author[1]{Cristiano Urban}[%
orcid=0000-0001-8417-0346,
email=cristiano.urban@inaf.it
]

\author[1,2]{Giuliano Taffoni}[
orcid=0000-0002-4211-6816,
email=giuliano.taffoni@inaf.it
]

\author[1]{Cristina Knapic}[
orcid=0000-0002-4752-6777,
email=cristina.knapic@inaf.it
]

\cortext[1]{Corresponding author.}

\begin{abstract}
We present the first release of the Parallel Power Measurement Toolkit ({\PPMT}), a C++20 library with a C interface that measures the energy consumed by user-defined code regions of MPI applications on CPUs (through RAPL) and NVIDIA GPUs (through NVML). {\PPMT} extends the single-process Power Measurement Toolkit ({\PMT}) to distributed memory: it aggregates the measurements of all MPI processes along the hardware topology and reports them per process, per socket, per node and for the whole run. We characterise the instrumentation overhead and the measurement error of the CPU back-end and show that both are small for regions lasting seconds. As a case study, we instrument the radio-interferometric imaging code {\RICK} and run strong-scaling tests from one to eight nodes on the CPU-only (DCGP) and GPU-accelerated (Booster) partitions of the Leonardo supercomputer. {\PPMT} reports the absolute energy-to-solution, time-to-solution and average power of each code region, exposes the load imbalance of the gridding step at socket level, 
and distinguishes slowdowns caused by waiting on I/O from changes in the power drawn by the hardware. On a single node the CPU partition runs {\RICK} faster and with less energy, while from five nodes on the GPU partition consumes 10--25\% less energy at a comparable time-to-solution; the best partition differs from kernel to kernel and changes with scale.
\end{abstract}

%%
%% Keywords.

\maketitle

%======================================================================
\section{Introduction}
%======================================================================

Large-scale simulations and data-processing pipelines run on supercomputers made of thousands of nodes, many of them equipped with GPUs. The power drawn by such systems is large: a single NVIDIA A100 GPU has a thermal design power of 400~W, so a node with four of them and its host processor can approach 2~kW at full load, and a system with thousands of such nodes draws several megawatts. Supercomputing centres operate within a fixed power envelope and an energy budget; for a given budget, the energy consumed by each run sets how many runs can be afforded, and therefore how long, how finely resolved, or how many ensemble members the simulations can be. Energy efficiency is thus a practical constraint on the science that a facility can deliver, in addition to an environmental concern.

Improving the energy efficiency of an application requires measuring where the energy goes. Compute nodes are heterogeneous: they combine one or more CPU sockets, possibly several NUMA domains and several GPUs, each with its own power domain. A measurement that is not aware of this topology, or that is not attributed to specific code regions, cannot tell which part of the code, and which device, is responsible for the energy consumed.

In this work we present the first release of the \textbf{Parallel Power Measurement Toolkit ({\PPMT})}, a library that measures the energy of user-defined code regions on CPUs and GPUs in MPI applications, and aggregates the measurements along the hardware topology. The contributions of the paper are:
\begin{itemize}
    \item the design of {\PPMT} and of its topology-aware aggregation (per process, socket, node and world), built on top of the single-process {\PMT} library \citep{corda2022pmtpowermeasurementtoolkit};
    \item a characterisation of the instrumentation overhead and of the measurement error of its CPU back-end;
    \item an application of {\PPMT} to the radio-interferometric imaging code {\RICK} \citep{Gheller2023, Lacopo2026} on the CPU-only and GPU-accelerated partitions of the Leonardo supercomputer, reporting absolute energy-to-solution, time-to-solution and power per code region, and showing what the hierarchical reports reveal.
\end{itemize}

Section~\ref{sec:related} reviews related tools, Section~\ref{sec:ppmt} describes {\PPMT}, Section~\ref{sec:rick} the use case, Section~\ref{sec:setup} the experimental setup, Section~\ref{sec:results} the results, and Section~\ref{sec:conclusions} concludes.

%======================================================================
\section{Related work}
\label{sec:related}
%======================================================================

Energy measurement tools for HPC differ in the level at which they operate and in what they attribute the energy to (Table~\ref{tab:related}).

\textbf{System-level monitoring and energy management.} ExaMon \citep{beneventi2017examon} collects fine-grained telemetry, including power, from all the nodes of a data centre into a scalable data-analytics infrastructure; it attributes energy to nodes and jobs, not to regions of the application code. EAR \citep{corbalan2020ear} is an energy management framework integrated with the resource manager: it provides job accounting and runtime optimisation (e.g.\ frequency selection) based on the detection of application phases. GEOPM \citep{eastep2017geopm} is a job-level power-management runtime that also offers a region mark-up interface and per-host region reports, but requires a system service and is oriented to power control. Variorum \citep{variorum} provides a vendor-neutral interface to read power and to set power knobs on CPUs and GPUs, at node level. These tools need system-level installation or privileges, and target facility operators or runtime control rather than the attribution of energy to code regions by the application developer.

\textbf{Application-level measurement.} PAPI \citep{PAPI} exposes hardware counters, including RAPL energy and GPU power through dedicated components, to an application or to higher-level tools; Score-P \citep{knupfer2012scorep} records energy metrics alongside its performance profiles and traces through PAPI and metric plugins. These tools measure each process separately, and combining the measurements of several MPI processes into socket- or node-level energy is left to the user or to post-processing. LIKWID \citep{treibig2010likwid} is widely used for energy measurements on CPUs: \texttt{likwid-powermeter} measures the RAPL energy of the sockets of a node over a whole run, while \texttt{likwid-perfctr} with its marker API measures user-defined code regions, reading socket-scope counters such as the package energy from a single hardware thread per socket, and \texttt{likwid-mpirun} runs it for every process of an MPI job. LIKWID is therefore the closest tool to {\PPMT} for CPU energy; it accesses the counters directly through model-specific registers, whereas {\PPMT} uses the Linux \texttt{powercap} interface through {\PMT}, and it does not produce per-tag socket, node and world energy reports or combine CPU and GPU energy in the same report. A quantitative comparison between {\PPMT} and LIKWID is the subject of ongoing work. {\PMT} \citep{corda2022pmtpowermeasurementtoolkit} offers a uniform, lightweight interface to many power sensors (RAPL, NVML, ROCm-SMI and external meters) for a single process.

{\PPMT} sits in the second group. It keeps the lightweight, library-level approach of {\PMT}, does not require a system service, and adds what a distributed application needs: synchronised measurement of the same code regions in all MPI processes, and their aggregation along the hardware topology into per-process, per-socket, per-node and global reports.

\begin{table}[htbp]
\centering
\caption{Energy measurement tools for HPC (qualitative comparison). ``Regions'': energy attributed to user-defined code regions; ``MPI aggregation'': energy of several MPI processes combined by the tool into socket, node or job totals.}
\label{tab:related}
\small
\begin{tabular}{@{}llccc@{}}
\toprule
\textbf{Tool} & \textbf{Level} & \textbf{CPU / GPU} & \textbf{Regions} & \textbf{MPI aggregation} \\
\midrule
ExaMon \citep{beneventi2017examon} & system monitoring & yes / yes & no (node, job) & system-wide \\
EAR \citep{corbalan2020ear} & system, runtime & yes / yes & phases & job \\
GEOPM \citep{eastep2017geopm} & job runtime & yes / yes & yes & per host \\
Variorum \citep{variorum} & node library & yes / yes & no & no \\
PAPI \citep{PAPI} & process library & yes / yes & yes & no \\
Score-P \citep{knupfer2012scorep} & process tool & via plugins & yes & post-processing \\
LIKWID \citep{treibig2010likwid} & process/MPI tool & yes / partial & yes & per process (\texttt{likwid-mpirun}) \\
{\PMT} \citep{corda2022pmtpowermeasurementtoolkit} & process library & yes / yes & yes & no \\
{\PPMT} (this work) & MPI library & yes / yes & yes & socket, node, world \\
\bottomrule
\end{tabular}
\end{table}

%======================================================================
\section{The Parallel Power Measurement Toolkit}
\label{sec:ppmt}
%======================================================================

{\PPMT} is a C++20 library, with a C interface, for the energy profiling of serial and MPI applications on CPUs and GPUs. It uses {\PMT} \citep{corda2022pmtpowermeasurementtoolkit}, unmodified, as the back-end that reads the hardware sensors, and turns it from a single-process tool into a parallel one: all MPI processes measure the same code regions, and the measurements are combined along the hardware topology.

\subsection{Usage}
The application creates one {\PPMT} object per MPI process, specifying whether CPUs, GPUs or both are measured and, for GPUs, the device used by the process. Code regions are delimited by start and stop calls carrying a label (a \emph{tag}); regions can be nested, and when the same tag is measured several times its energy and duration are accumulated, and the number of iterations is recorded. At the end of the run a single call performs the aggregation and writes the reports. The C interface allows C codes, such as {\RICK}, to be instrumented without changes to their build system other than linking the library.

\subsection{Topology-aware aggregation}
At initialisation {\PPMT} discovers the topology of the allocation and builds MPI communicators that group the processes sharing a socket and a node. At the end of the run, the measurements of each tag are reduced along this hierarchy:
\begin{itemize}
    \item \textbf{Socket level:} the processes bound to the same CPU socket;
    \item \textbf{Node level:} all sockets and GPUs of a compute node;
    \item \textbf{World level:} the whole MPI communicator, giving the total energy of the run.
\end{itemize}
For each tag and level the reports give minimum, maximum, average, total and standard deviation of energy and time, and the average power. The reports make load imbalance visible (e.g.\ processes or sockets that spend more time or energy in a region than others), which is lost in a single global number (Section~\ref{sec:res:hier}).

\subsection{Device back-ends}
\begin{itemize}
\item \textbf{CPU (RAPL).} {\PPMT} reads the Running Average Power Limit (RAPL) energy counters through the Linux \texttt{powercap} interface and reports the energy of the \emph{package} domain (the DRAM domain is read but not included). The counter is per socket: all the processes bound to a socket read the same counter, each over its own region window. To avoid counting the socket several times, the energy of a socket is taken as the maximum among those of its processes (the process with the widest window), and socket energies are summed at node and world level. Processes must therefore be bound to cores before {\PPMT} is initialised.
\item \textbf{GPU (NVML).} Each process measures the GPU it uses through the NVIDIA Management Library; since GPUs are not shared, the energies of the GPUs are summed at node and world level.
\item \textbf{GPU (ROCm-SMI).} Support for AMD GPUs is under development and will be integrated in future releases to ensure comprehensive heterogeneous hardware coverage.
\end{itemize}

The library is designed to keep its footprint small: per-tag data are aligned to cache lines to avoid false sharing, and the measurement path is resolved at compile time through templates. The source code is publicly available on the INAF GitLab\footnote{\url{https://www.ict.inaf.it/gitlab/energy/ppmt}}; release v0.1.1 was used in this work (its measurement and aggregation logic is unchanged in the current release, v0.1.2).

\subsection{Overhead and measurement error}
\label{sec:overhead}
A detailed study of the overhead and of the measurement error of {\PPMT} will be presented in a forthcoming paper \citep{goz_ppmt_inprep}; here we summarise the results for the CPU (RAPL) back-end, which were obtained with synthetic kernels on a single-socket node.

The {\PMT} RAPL back-end does not read the counter when a region starts or stops: a background thread samples it every $T \simeq 100$~ms, and the start and stop calls return the latest sample. A call costs a few microseconds ($\approx 6~\mu$s measured) if a new sample is available since the previous call on the sensor, and otherwise sleeps for one period ($\approx 100$~ms). The sampling thread uses about 0.2\% of a core. Hence:
\begin{itemize}
    \item \textbf{Overhead.} The time overhead is the number of calls that sleep times $\approx 100$~ms; a call sleeps when it follows the previous call by less than one period, e.g.\ when two regions are measured back-to-back. In the instrumentation of {\RICK} (Section~\ref{sec:profiling}) at most four calls per iteration sleep, i.e.\ at most $\approx 0.4$~s per iteration, which is 0.8--2.8\% of the duration of the whole application (14--47~s per iteration, Table~\ref{tab:absolute}); these sleeps fall outside the kernel regions, three of them inside \texttt{main}. As a cross-check, on one DCGP node the duration of the \texttt{main} region measured by {\PPMT} exceeds the wall-clock time measured by {\RICK} by 0.1~s per iteration, i.e.\ one sleep.
    \item \textbf{Measurement error.} The reported window is aligned to the sampling grid, so it may be shifted by up to one period at each end of the region. The relative energy error of a single region of length $\tau$ is bounded by $T/\tau$, with a standard deviation not larger than $T/(2\tau)$. For the regions measured in this work ($\tau \geq 1.3$~s per iteration) this gives a standard uncertainty below 4\% for the shortest regions (FFT at eight nodes) and below 1\% for the whole application.
    This bound refers to the energy measured by a single process. At socket level, {\PPMT} reports the largest energy among the processes that read the same counter, and at node and world level the sum over the sockets, divided by the duration of the slowest process; this assumes that the processes execute each region in a synchronised, balanced way. When the assumption does not hold, or when regions are short and measured back-to-back, the reported power can differ from the power read by a typical process of the socket (the median over its processes). In our runs the difference is below 5\% for the \texttt{main}, \texttt{fft} and \texttt{correction} regions on two or more DCGP nodes and for all regions on the Booster (one socket per node), but reaches 15--22\% for the \texttt{correction} and the \texttt{fft} on one DCGP node; there, the 803~W per node reported for the \texttt{correction}, above the sustained limit of the two packages (about 700~W), is an overestimate. For the \texttt{gridding}, whose load is imbalanced, dividing the energy of sockets that complete the region early by the duration of the slowest process lowers the reported power, by up to 15\% on two to five DCGP nodes.
\end{itemize}
The overhead and the error of the NVML back-end, as well as multi-socket configurations, are beyond the scope of this summary. The absolute accuracy of the measurements is that of the hardware sensors themselves, whose limitations are documented for RAPL \citep{khan2018rapl} and for the NVML power sensors of recent NVIDIA GPUs \citep{yang2023nvml}.

%======================================================================
\section{The Use Case: RICK Code}
\label{sec:rick}
%======================================================================
The \texttt{R}adio \texttt{I}maging \texttt{C}ode \texttt{K}ernels ({\RICK}) \citep{Gheller2023} is a parallel radio-interferometric imaging code designed to process the large data volumes of next-generation radio telescopes such as SKA, by offloading the computationally intensive steps (gridding, Fast Fourier Transforms and phase correction) to multi-core CPUs and GPUs.

\subsection{Algorithmic overview}
\label{sec:algorithmic_overview}
Wide-field imaging with non-coplanar interferometers must account for the $w$-term, since a standard two-dimensional Fourier transform introduces non-negligible errors away from the phase centre. {\RICK} implements a $w$-stacking algorithm in which visibilities are projected onto their closest discrete $w$-planes \citep{Gheller2023}. We use {\RICK} version 2.0 \citep{DeRubeis_2025, Lacopo2026}. Its workflow consists of six phases; after reading the data and distributing them among the MPI processes (domain decomposition, bucket sort and communication), the three phases profiled here are:
\begin{enumerate}
    \item \textbf{Gridding:} the visibilities are convolved with a Kaiser–Bessel kernel onto the Cartesian slab of the mesh owned by each process.
    \item \textbf{Fast Fourier Transform:} the $w$-planes are transformed with the Highly Efficient FFT for Exascale ({\HEFFTE}) library \citep{ayala2022}, which, unlike the parallel versions of \texttt{FFTW}, supports the non-uniform slabs produced by the domain decomposition of {\RICK}.
    \item \textbf{Phase correction and image writing} (tag \texttt{correction}): a coordinate-dependent phase correction is applied to each $w$-plane, the planes are summed along the $w$-axis to form the dirty image ($w$-stacking), and the image is written to disk with MPI-I/O.
\end{enumerate}

\subsection{Portability}
\label{sec:portability}
On CPUs {\RICK} uses a hybrid MPI+OpenMP parallelisation; on GPUs it uses CUDA, HIP or OpenMP offloading. The distributed FFTs are delegated to {\HEFFTE}, which maps to FFTW on CPUs and to the vendor libraries on GPUs (cuFFT, rocFFT, oneMKL). The same source code therefore runs on both Leonardo partitions used in this work.

%======================================================================
\section{Experimental Setup and Methodology}
\label{sec:setup}
%======================================================================

\subsection{Leonardo@CINECA}
Leonardo is a pre-exascale EuroHPC system hosted by CINECA at the Bologna Technopole, Italy, with two main partitions.

\textbf{Booster module} (GPU-accelerated). Each node has one Intel Xeon Platinum 8358 (Ice Lake) CPU with 32 cores at 2.6~GHz, 512~GB of DDR4-3200 memory, and four NVIDIA A100 SXM GPUs with 64~GB of HBM2e each (a Leonardo-specific variant: the commercial A100 has 40 or 80~GB), connected by NVLink 3.0 (200~GB/s per pair). Nodes are interconnected by NVIDIA Mellanox HDR InfiniBand.

\textbf{Data-Centric General Purpose (DCGP) module} (CPU only). Each node has two Intel Xeon Platinum 8480+ (Sapphire Rapids) CPUs with 56 cores each at 2.0~GHz (112 cores per node) and 512~GB of DDR5-4800 memory. Nodes are interconnected by NVIDIA Mellanox HDR InfiniBand.

\subsection{Profiling strategy}
\label{sec:profiling}
{\RICK} is instrumented through the C interface of {\PPMT}. Each MPI process creates one {\PPMT} object; on the Booster partition it also measures the GPU assigned to it (one GPU per process, selected as the process rank modulo the number of GPUs in the node). The whole workflow is executed five times in a loop. In each iteration, a tag \texttt{main} encloses the whole workflow, and three nested tags enclose the profiled phases: \texttt{gridding}, \texttt{fft} and \texttt{correction}. CPU energy (RAPL, package domain) and GPU energy (NVML) are measured for each tag.
On the Booster partition, the GPU measurement of each tag is nested inside the CPU one: the energy of a region is the sum of the CPU and GPU energies, and its duration is the one measured on the CPU, which is the duration seen by the application since the GPU is used synchronously.

Since {\PPMT} accumulates the measurements of a tag over the iterations, the energies and times reported by {\PPMT} are sums over the five iterations. In the following we report them divided by five, i.e.\ as averages per iteration, which include the first iteration (about 27\% longer than the others on one DCGP node, because of warm-up effects). Times are the maximum over the processes, i.e.\ the duration of the region for the application. The error bars in the figures are the standard deviation among the sockets (DCGP) or among the nodes (Booster) of the run, and for single-node runs among the sockets (DCGP) or the processes (Booster): they measure the spread of the energy across the hardware, not the run-to-run variability.

\subsection{Dataset and configuration}

\begin{table}[htbp]
\centering
\caption{Configuration of one compute unit (one node) on the two partitions, used as the reference for the strong-scaling tests.}
\label{table:compute_units}
\small
\begin{tabular}{@{}lllcccl@{}}
\toprule
HW & Partition & Configuration & MPI tasks & OMP threads & GPUs & Compiler\\
\midrule
CPU & DCGP & MPI + OpenMP & 56 & 2 & 0 & GNU 12.2.0\\
CPU + GPU & Booster & MPI + OpenMP (GPU) & 4 & 8 & 4 & NVHPC 25.11.0\\
\bottomrule
\end{tabular}
\end{table}

Tests use a MeerKAT dataset \citep{Botteon2025} with a memory requirement of 48~GB. The image has $8192^{2}$ pixels and 32 $w$-planes, for a grid of 32~GB, as in \citep{Lacopo2026}. Table~\ref{table:compute_units} lists the configuration of one node on each partition; strong-scaling tests use from one to eight nodes. Note that the two configurations differ in the number of MPI processes per node (56 vs 4): this affects the phases that do not run on the GPU, such as reading and writing data with MPI-I/O.

\subsection{Metrics}
Let $T_N$, $E_N$ and $P_N = E_N/T_N$ be the time-to-solution, the energy-to-solution and the average power of a region on $N$ nodes. Besides these absolute quantities, we use the time and energy speed-ups
\begin{equation}
    S_T(N) = \frac{T_1}{T_N}, \qquad S_E(N) = \frac{E_1}{E_N}.
\end{equation}
Under ideal strong scaling $S_T(N) = N$; if, in addition, each node draws the same power as in the single-node run ($P_N = N P_1$), the energy does not change and $S_E(N) = 1$. Values of $S_E$ below 1 mean that the same work costs more energy on more nodes.

Following \citep{lacopo2025} we also use the normalized green productivity
\begin{equation}
    GP_{norm}(N) = \frac{1}{N}\,\frac{S_T(N)}{S_E(N)} = \frac{P_N}{N\,P_1},
\end{equation}
where the second equality follows from $E = P\,T$. Despite its name, $GP_{norm}$ is \emph{not} a higher-is-better metric: it is the ratio between the average power per node on $N$ nodes and on one node, and its reference value is 1. It separates the two causes of a low $S_E$: $GP_{norm} \approx 1$ means that each node draws the same power as in the single-node run, so the energy grows only because the run does not scale in time; $GP_{norm} < 1$ means that nodes draw less power at scale (e.g.\ because processors stall and lower their frequency and voltage), which partly compensates the poor time scaling; $GP_{norm} > 1$ means that nodes draw more power at scale. Note that {\PPMT} measures CPU packages and GPUs, not the network, memory or other node components.

%======================================================================
\section{Results and Discussion}
\label{sec:results}
%======================================================================

\subsection{Absolute energy, time and power}
\label{sec:res:abs}

\begin{table}[htbp]
\centering
\caption{Energy-to-solution $E$, time-to-solution $T$ and average power per node $P/N$ of each region, per iteration, on one and eight nodes (DCGP: CPU packages; Booster: CPU package and four GPUs per node). 
$^\dagger$Affected by the socket-level aggregation of short, back-to-back regions on one node (Section~\ref{sec:overhead}): the median over the processes gives 698, 556 and 695~W per node for the \texttt{gridding}, \texttt{fft} and \texttt{correction}; the 803~W of the \texttt{correction} exceed the sustained limit of the two packages (about 700~W) and are overestimated.}
\label{tab:absolute}
\small
\setlength{\tabcolsep}{4pt}
\begin{tabular}{@{}l rrr rrr rrr rrr@{}}
\toprule
 & \multicolumn{6}{c}{\textbf{1 node}} & \multicolumn{6}{c}{\textbf{8 nodes}} \\
\cmidrule(lr){2-7} \cmidrule(l){8-13}
 & \multicolumn{3}{c}{DCGP} & \multicolumn{3}{c}{Booster} & \multicolumn{3}{c}{DCGP} & \multicolumn{3}{c}{Booster} \\
\cmidrule(lr){2-4} \cmidrule(lr){5-7} \cmidrule(lr){8-10} \cmidrule(l){11-13}
\textbf{Region} & $E$ [kJ] & $T$ [s] & $P/N$ [W] & $E$ & $T$ & $P/N$ & $E$ & $T$ & $P/N$ & $E$ & $T$ & $P/N$ \\
\midrule
Main & 20.9 & 30.5 & 683 & 26.1 & 47.2 & 554 & 75.4 & 14.2 & 663 & 64.2 & 14.6 & 551 \\
Gridding & 7.5$^\dagger$ & 10.5 & 716$^\dagger$ & 3.8 & 6.6 & 582 & 12.7 & 2.6 & 608 & 14.4 & 3.3 & 550 \\
FFT & 4.8$^\dagger$ & 7.0 & 679$^\dagger$ & 5.7 & 9.9 & 570 & 7.3 & 1.3 & 688 & 7.4 & 1.6 & 562 \\
Correction & 4.6$^\dagger$ & 5.7 & 803$^\dagger$ & 2.1 & 3.6 & 566 & 33.0 & 6.4 & 645 & 16.8 & 3.8 & 559 \\
\bottomrule
\end{tabular}
\end{table}

Table~\ref{tab:absolute} reports the absolute quantities measured by {\PPMT} on one and eight nodes. Three observations follow.

\textbf{The best partition depends on scale and on the kernel.} For the whole application (\texttt{main}), one DCGP node is faster (30.5 vs 47.2~s) and consumes less energy (20.9 vs 26.1~kJ) than one Booster node; on one Booster node much of the time is spent in phases that run on the CPU with only four MPI processes, such as reading and redistributing the data. The Booster scales better in time, and from five nodes on it consumes 10--25\% less energy than the DCGP at a comparable time-to-solution (64.2 vs 75.4~kJ on eight nodes). The \texttt{gridding} is cheaper on the Booster up to two nodes (3.8 vs 7.5~kJ on one node) and on the DCGP from three nodes on (12.7 vs 14.4~kJ on eight nodes); the \texttt{fft} costs about the same energy on both partitions from five nodes on, and is faster on the DCGP; the \texttt{correction} costs 2--3 times less energy on the Booster at all scales except four nodes, where slow MPI-I/O writes lengthened the Booster run (Section~\ref{sec:res:booster}).

\textbf{Power per node is nearly constant.} On the DCGP partition, a node draws 550--700~W in all regions and at all scales, close to the sustained limit of its two packages (thermal design power of 350~W each); the higher values on one node in Table~\ref{tab:absolute} are a measurement artefact (see its caption). On the Booster partition, a node draws 550--580~W, of which about 240~W for the CPU package and about 80~W for each of the four GPUs. The CPU package therefore runs close to its thermal design power (250~W), while the GPUs run far below theirs (400~W) in all the profiled regions, close to their idle power (Section~\ref{sec:res:hier}): more than half of the energy of a Booster node is drawn by GPUs that are mostly idle. This is a first indication of where the GPU implementation of {\RICK} can be improved.

\textbf{Absolute values are needed to compare partitions.} The speed-ups $S_E$ and $GP_{norm}$ discussed below are normalised to the single-node run \emph{of each partition}, and describe how energy scales, not how much energy is used. A partition with a worse $S_E$ may still consume less energy: the \texttt{gridding} has $S_E(8) = 0.27$ on the Booster and $0.59$ on the DCGP, but on eight nodes the Booster uses only 14\% more energy than the DCGP.

\subsection{Scaling on the DCGP partition (CPU only)}

\begin{figure}[!htbp]
\centering
    \begin{subfigure}[b]{0.49\textwidth}
        \centering
        \includegraphics[width=\linewidth]{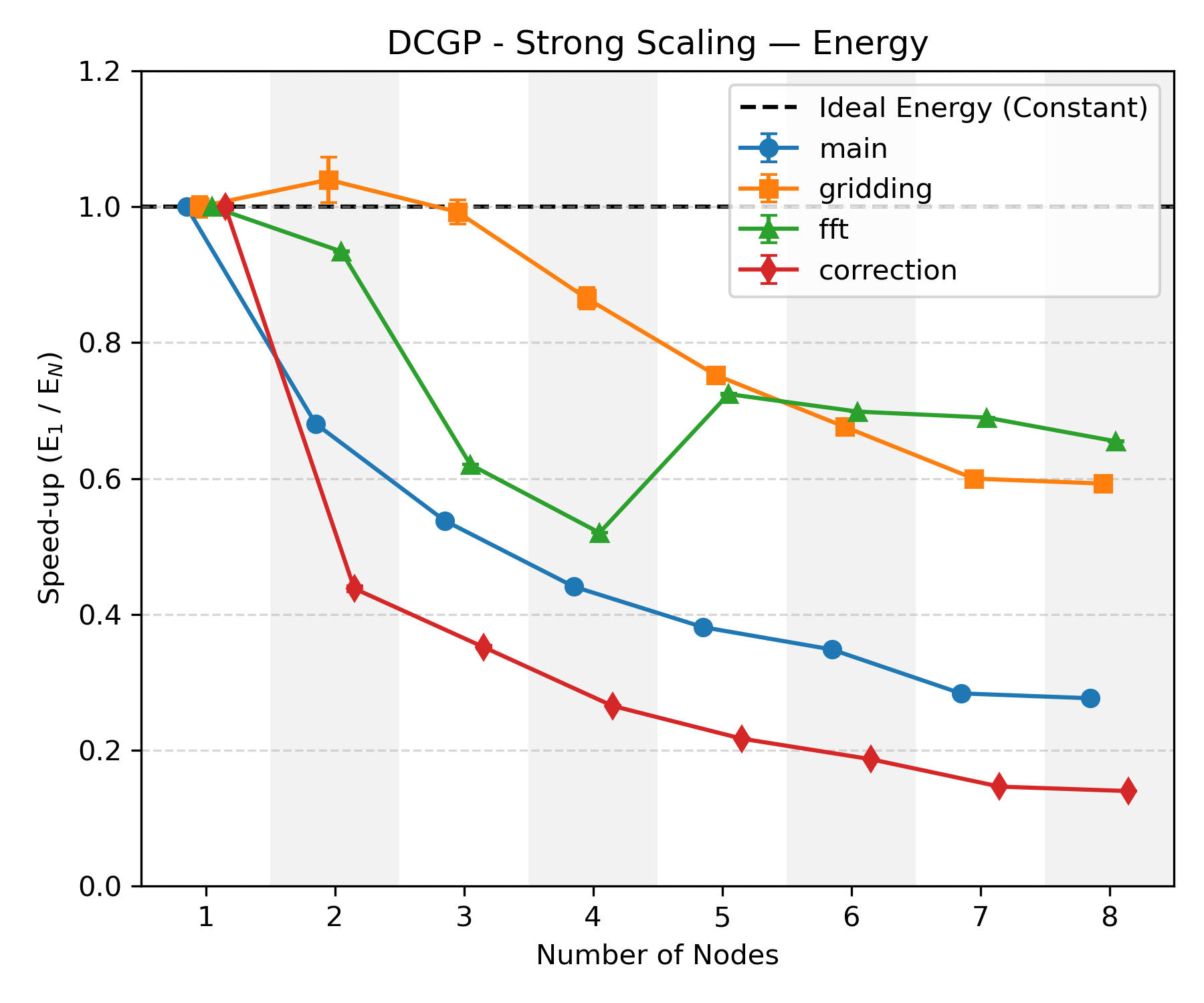}
        \caption{Leonardo@DCGP partition.}
        \label{fig:dcgp_energy_scaling}
    \end{subfigure}
    \hfill
    \begin{subfigure}[b]{0.49\textwidth}
        \centering
        \includegraphics[width=\linewidth]{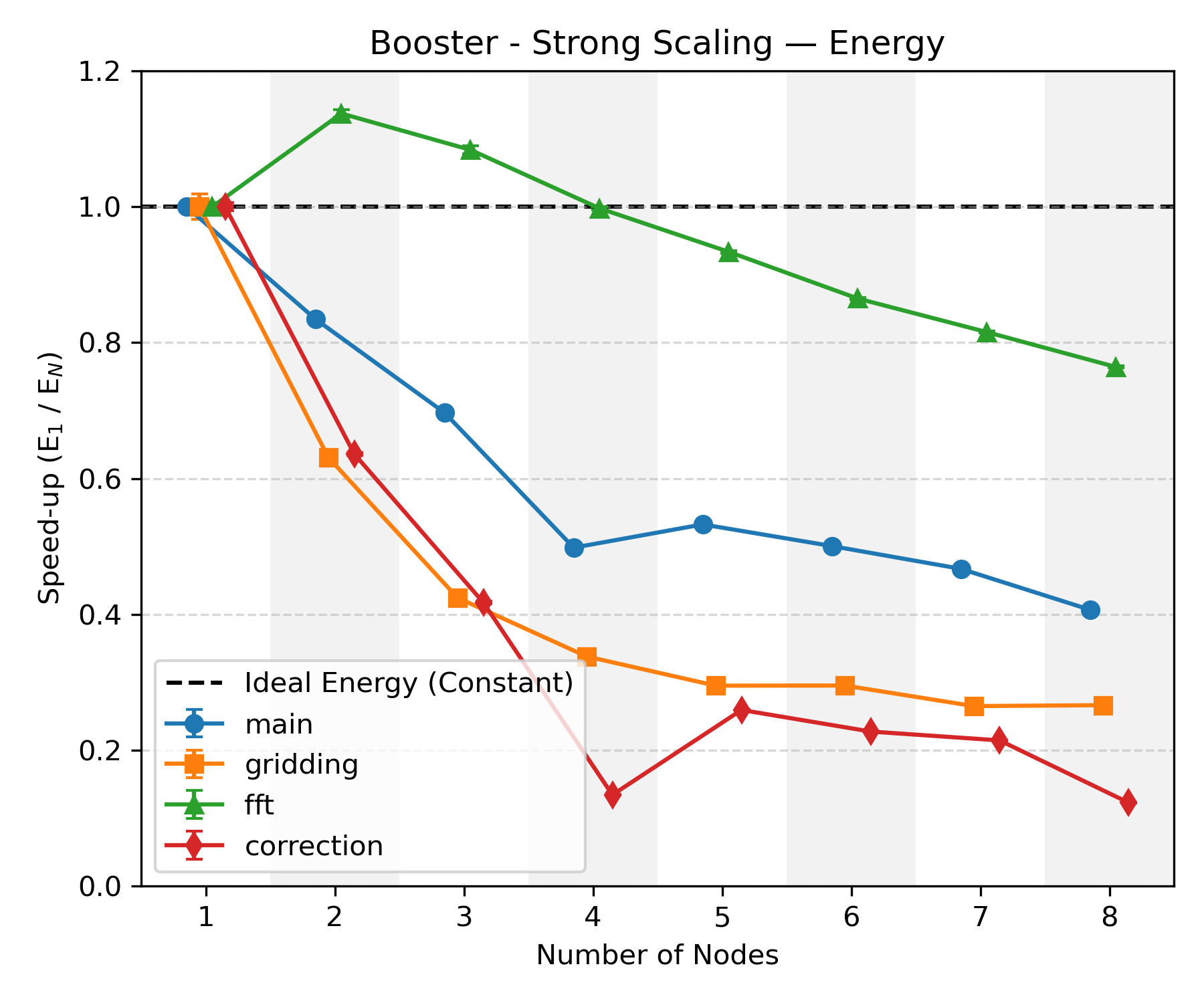}
        \caption{Leonardo@Booster partition.}
        \label{fig:booster_energy_scaling}
    \end{subfigure}
\caption{Strong-scaling energy speed-up $S_{E}(N) = E_{1}/E_{N}$ (reference value 1).}
\label{fig:energy_scaling}
\end{figure}

\begin{figure}[htbp]
\centering
    \begin{subfigure}[b]{0.49\textwidth}
        \centering
        \includegraphics[width=\linewidth]{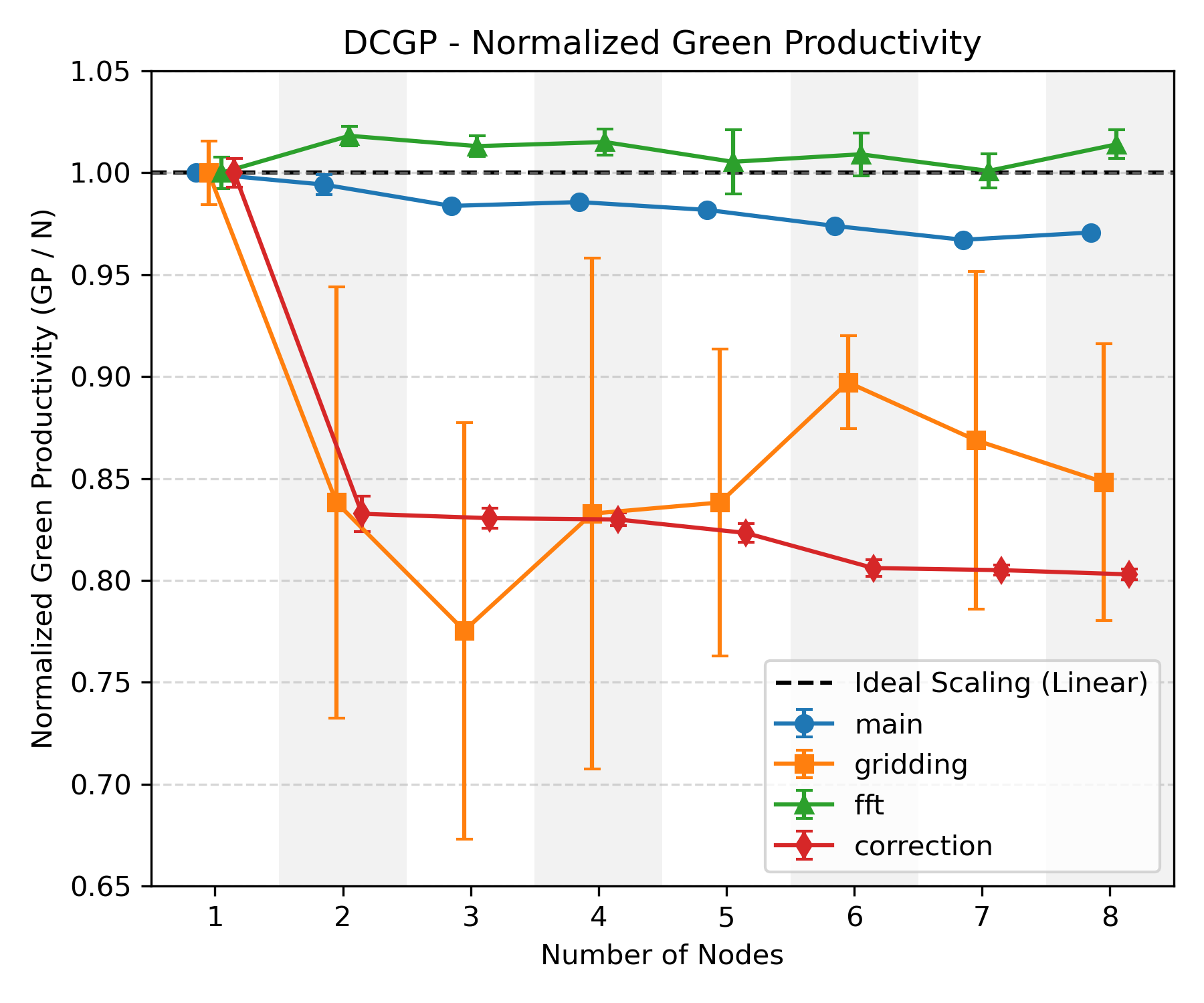}
        \caption{Leonardo@DCGP partition.}
        \label{fig:dcgp_gp}
    \end{subfigure}
    \hfill
    \begin{subfigure}[b]{0.49\textwidth}
        \centering
        \includegraphics[width=\linewidth]{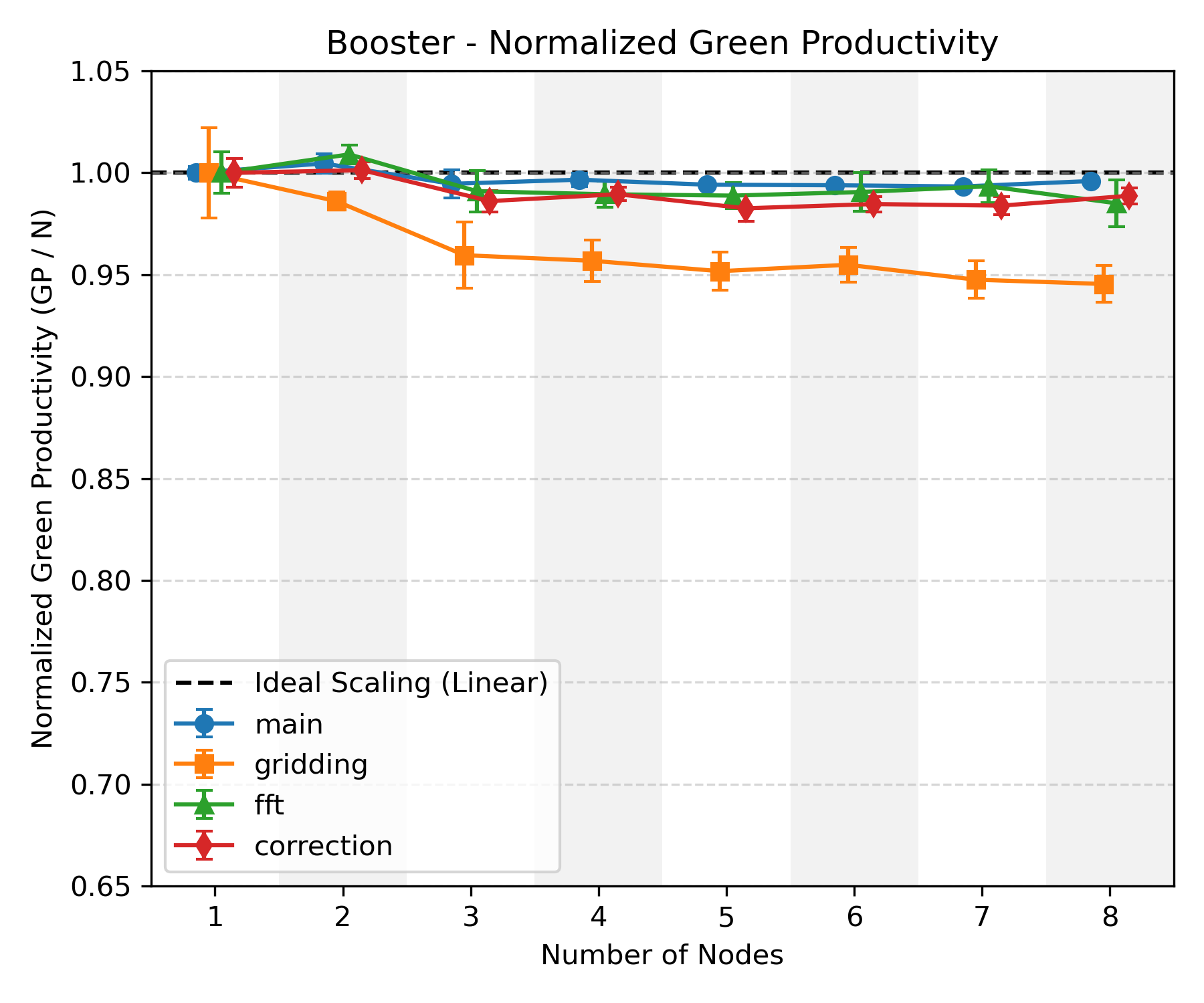}
        \caption{Leonardo@Booster partition.}
        \label{fig:booster_gp}
    \end{subfigure}
\caption{Strong-scaling normalized green productivity $GP_{norm}(N) = S_{T}(N)/(N \cdot S_{E}(N)) = P_N/(N P_1)$, i.e.\ the power per node relative to the single-node run (reference value 1).}
\label{fig:gp}
\end{figure}

Figures~\ref{fig:dcgp_energy_scaling} and~\ref{fig:dcgp_gp} show $S_E$ and $GP_{norm}$ on the DCGP partition; Table~\ref{table:metrics_summary} summarises the values on eight nodes.
\begin{itemize}
    \item \textbf{Main.} The energy grows steadily with the number of nodes, $S_{E}(8) \simeq 0.28$, while $GP_{norm}(8) \simeq 0.97$: the power per node does not change, and the energy grows because the time does not scale ($S_T(8) = 2.15$).
    \item \textbf{Gridding.} $S_{E}(8) \simeq 0.59$ with $S_T(8) = 4.02$. The power per node drops ($GP_{norm}(8) \simeq 0.85$): as shown in Section~\ref{sec:res:hier}, part of the processes finish early and wait for the others, and the sockets draw less power while waiting. On two to five nodes the drop is partly an effect of the aggregation, which divides the socket energies by the duration of the slowest process (Section~\ref{sec:overhead}); on eight nodes the two estimates agree.
    \item \textbf{FFT.} The best energy scaling on the DCGP, $S_{E}(8) \simeq 0.65$, with $S_T(8) = 5.31$ and constant power per node ($GP_{norm}(8) \simeq 1.01$).
    \item \textbf{Correction.} The time does not decrease with the number of nodes ($S_T(8) = 0.90$), so the energy grows almost linearly with $N$, $S_{E}(8) \simeq 0.14$; the power per node drops ($GP_{norm}(8) \simeq 0.80$). The region is dominated by writing the image with MPI-I/O: the $w$-stacking computation takes about 15\% of it on one node, and the writing time does not decrease when more processes write.
\end{itemize}

\subsection{Scaling on the Booster partition (CPU + GPU)}
\label{sec:res:booster}

Figures~\ref{fig:booster_energy_scaling} and~\ref{fig:booster_gp} show the same metrics on the Booster partition, including the energy of the CPU package and of the GPUs.
\begin{itemize}
    \item \textbf{Main.} $S_{E}(8) \simeq 0.41$, better than on the DCGP, with $S_T(8) = 3.24$. The power per node is constant at all scales ($GP_{norm} = 0.99$--$1.01$).
    \item \textbf{Gridding.} The time scales poorly ($S_T(8) = 2.01$) and the power per node stays constant ($GP_{norm}(8) \simeq 0.95$), so $S_{E}(8) \simeq 0.27$. Unlike the CPU sockets of the DCGP, the Booster nodes do not lower their power while the gridding scales poorly.
    \item \textbf{FFT.} The best scaling on the Booster: $S_T(8) = 6.02$ and $S_{E}(8) \simeq 0.76$, with constant power ($GP_{norm}(8) \simeq 0.99$).
    \item \textbf{Correction.} $S_{E}(8) \simeq 0.12$ and $S_T(8) = 0.97$, with constant power per node ($GP_{norm}(8) \simeq 0.99$). On four and eight nodes the duration of this region is about 2.5 and 1.4 times the trend of the other scales (6.9 and 3.8~s per iteration instead of $\approx 2.7$~s),
    because the MPI-I/O writing of the image was slower in some iterations: according to the internal timers of {\RICK}, on four nodes one write took 23~s instead of about 2.6~s, and on eight nodes three writes out of five took 4--5~s instead of about 2~s.
     Since the power per node is unchanged, {\PPMT} shows that these runs were longer, not more power-hungry: the processors and GPUs were waiting for the I/O to complete, not behaving differently. With the available data we cannot tell whether the slower writes were due to the parallel file system or to the inter-node communication involved in MPI-I/O. The same writes also lengthen the \texttt{main} region on four and eight nodes.
\end{itemize}

\begin{table}[!htbp]
\centering
\caption{Scaling metrics on eight nodes (DCGP vs.\ Booster). Reference values: $S_T = 8$, $S_E = 1$, $GP_{norm} = 1$.}
\label{table:metrics_summary}
\small
\begin{tabular}{@{}lcccccc@{}}
\toprule
 & \multicolumn{3}{c}{\textbf{DCGP (CPU)}} & \multicolumn{3}{c}{\textbf{Booster (CPU + GPU)}} \\
\cmidrule(lr){2-4} \cmidrule(l){5-7}
\textbf{Region} & $S_T$ & $S_E$ & $GP_{norm}$ & $S_T$ & $S_E$ & $GP_{norm}$ \\
\midrule
Main       & 2.15 & 0.28 & 0.97 & 3.24 & 0.41 & 1.00 \\
Gridding   & 4.02 & 0.59 & 0.85 & 2.01 & 0.27 & 0.95 \\
FFT        & 5.31 & 0.65 & 1.01 & 6.02 & 0.76 & 0.99 \\
Correction & 0.90 & 0.14 & 0.80 & 0.97 & 0.12 & 0.99 \\
\bottomrule
\end{tabular}
\end{table}

\subsection{What the hierarchical reports show}
\label{sec:res:hier}

\begin{figure}[htbp]
\centering
\includegraphics[width=\linewidth]{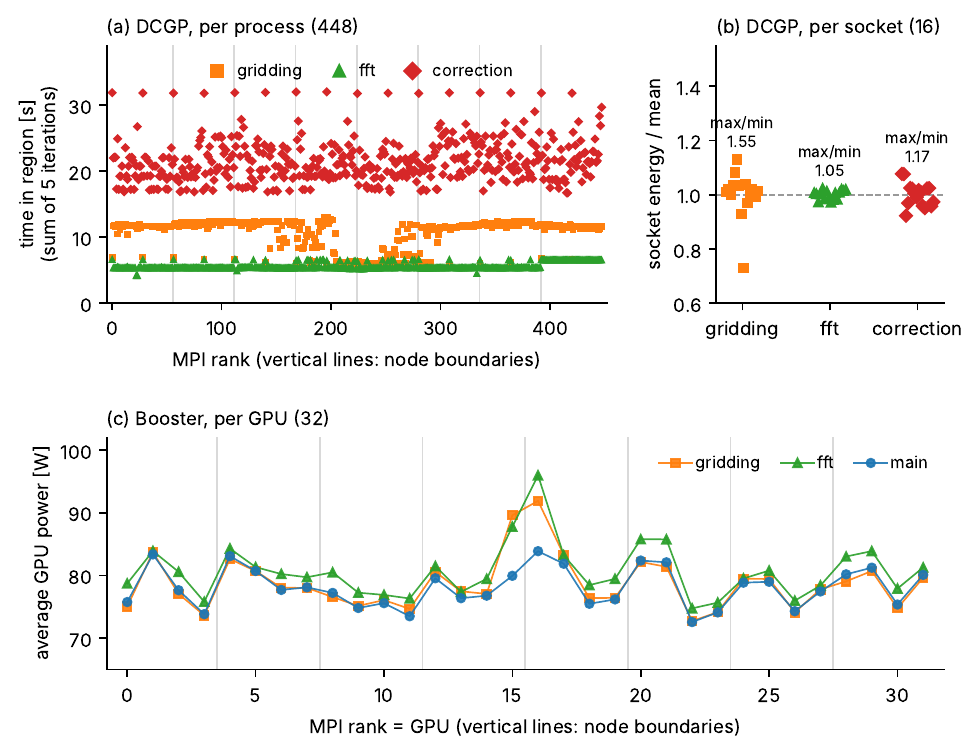}
\caption{Per-process, per-socket and per-GPU reports of {\PPMT} for {\RICK} on eight nodes. (a) DCGP (448 MPI processes): time spent by each process in each region, summed over the five iterations. (b) DCGP (16 sockets): energy of each socket, normalised to the mean over the sockets. 
(c) Booster (32 MPI processes, one GPU each): average power of each GPU, i.e.\ its energy divided by the duration of the region measured on the CPU of its process, in the \texttt{gridding}, the \texttt{fft} and the whole run (\texttt{main}).}
\label{fig:hierarchy}
\end{figure}

Global totals hide how the energy is distributed across the hardware. Figure~\ref{fig:hierarchy} shows the per-process, per-socket and per-GPU reports of {\PPMT} on eight nodes of the two partitions.

On the DCGP (Figure~\ref{fig:hierarchy}a,b), in the \texttt{fft} all processes spend about the same time and all sockets consume the same energy (max/min 1.05). In the \texttt{gridding}, instead, the processes in the middle of the rank range spend about half the time of the others (5.6 vs 12~s over five iterations): the Gaussian domain decomposition of {\RICK} assigns them a different amount of work, and they wait for the slowest processes. The imbalance is visible at socket level as a spread of the energy (max/min 1.55), and explains the reduced power per node of this region on the DCGP ($GP_{norm} = 0.85$). In the \texttt{correction}, the time spent by the processes varies by a factor of two, reflecting the MPI-I/O writes.

On the Booster the picture is different. All 32 processes spend about the same time in each region (15.8--16.4~s in the \texttt{gridding}, within 10\% in the \texttt{fft}): the imbalance of the gridding observed with 448 processes does not appear with 32, so it depends on the configuration and not only on the algorithm. The per-GPU reports (Figure~\ref{fig:hierarchy}c) show instead that the GPUs do not draw the same power. Outside the profiled regions, where the GPUs are essentially idle, their average power ranges from 72 to 82~W, and the same GPUs are the most and the least power-hungry in every region (Spearman rank correlation $\geq 0.84$ between the per-GPU power in any two regions). Since most runs were executed on the same nodes, we could follow each physical GPU across runs: its idle power is reproducible to within 0.3~W (standard deviation over the runs, 28 GPUs observed in at least three runs), while different GPUs differ by 3~W (standard deviation), with GPUs 0 and 1 of each node drawing about 4~W more than GPUs 2 and 3. The differences are therefore a property of the individual devices or of their position in the node (e.g.\ manufacturing variability or cooling), or of their power sensors, and not of the workload. On top of this baseline, the GPUs of ranks 15 and 16, at the centre of the domain decomposition, draw 8--12~W more in the \texttt{gridding} and the \texttt{fft} than over the whole run (up to 96~W). In the \texttt{gridding} they are also the slowest processes, although only by 4\%, consistent with a larger share of the work. In the \texttt{fft} they are instead the fastest: having left the gridding last, they wait less for the other processes inside the distributed FFT, so that a larger fraction of their window is spent computing. Since the time measured by {\PPMT} for a process includes the time it spends waiting for the others, the average power of a region reflects both the work and the waiting of each process.

These diagnoses require measuring every process and every device and aggregating the measurements along the topology, which is what {\PPMT} provides.

%======================================================================
\section{Conclusions}
\label{sec:conclusions}
%======================================================================

We presented the first release of {\PPMT}, a library that extends {\PMT} to MPI applications: it measures the energy of user-defined code regions on CPUs (RAPL) and NVIDIA GPUs (NVML) in all processes, and aggregates the measurements along the hardware topology into per-process, per-socket, per-node and global reports. For the CPU back-end, the overhead is a sleep of about 100~ms for each call that follows the previous one by less than the sampling period, and the energy error of a region of length $\tau$ is bounded by $T/\tau$ with $T \simeq 100$~ms; both are small for regions lasting seconds.

Applied to the radio-imaging code {\RICK} on the two partitions of Leonardo, with a few lines of instrumentation, {\PPMT} provided: the absolute energy-to-solution, time-to-solution and power of each code region on CPU-only and GPU-accelerated nodes; the scaling of energy and power with the number of nodes; 
the load imbalance of the gridding at process and socket level on the CPU partition, and the differences in power between individual GPUs on the GPU partition; and the distinction between slowdowns caused by waiting on I/O and changes in the power drawn by the hardware. For {\RICK}, these measurements show that the most energy-efficient partition changes with the number of nodes and from kernel to kernel, that the GPUs of the Booster nodes run far below their power limit, and that the writing of the image does not scale; they also show the value of a performance-portable code that can run each workload on the partition that suits it best.

Future work includes support for AMD GPUs through ROCm-SMI and a detailed description of the library, of its overhead and of its measurement error \citep{goz_ppmt_inprep}, where we also investigate further how the configuration of the node affects the per-process measurements on the CPU partition.

%%
%% The acknowledgments section
\begin{acknowledgments}

This work has been supported by
National Centre for HPC, Big Data and Quantum Computing (ICSC) within the framework of INAF USC-C - Computing.
We gratefully acknowledge the collaboration and resources provided by the Italian Center for Astronomical Archives (IA2).
We gratefully acknowledge the computational
resources provided by the Pleiadi Call 6 project at Pleiadi@INAF, which enabled this work.
We acknowledge the CINECA award under the ISCRA-C initiative (Project IsCd2), for the availability of high-performance computing resources.
We acknowledge fruitful discussions with Brigitte Gatto and Hendrik Heinl.

\end{acknowledgments}

\section*{Declaration on Generative AI}

 During the preparation of this work, the author(s) used
 LLM Inference Cluster hosted at INAF-OATs for grammar and spelling check. After using this service, the authors reviewed and edited the content as needed and take full responsibility for the publication’s content.

%%
%% Define the bibliography file to be used
\bibliography{bibliography}

\end{document}